\documentclass[journal]{IEEEtran}

\ifCLASSINFOpdf

\else

\fi

\usepackage{amsthm}
\usepackage{epsfig} 
\usepackage{epstopdf}
\usepackage{amsmath}
\usepackage{amsthm}
\usepackage{comment}
\usepackage{url}
\usepackage{algorithm}
\usepackage{algorithmic}
\usepackage{mathtools}

\usepackage{amssymb}
\usepackage{amsmath}
\usepackage{enumerate}
\usepackage{autobreak}  
\usepackage{multirow} 
\usepackage{booktabs} 
\usepackage{makecell}	
\usepackage{threeparttable} 

\usepackage[none]{hyphenat} 

\usepackage{amsfonts}
\usepackage{bm}
\usepackage{color}
\usepackage{cite}
\usepackage{stfloats}
\usepackage{placeins}
\usepackage{chemarrow}
\usepackage{extarrows}
\allowdisplaybreaks

\usepackage[dvipsnames]{xcolor}

\theoremstyle{definition}

\theoremstyle{definition}

\newtheorem{remark}{Remark}

\usepackage{comment}
\usepackage{ifthen}
\newboolean{showcomments}
\setboolean{showcomments}{true}
\newcommand{\su}[1]{\ifthenelse{\boolean{showcomments}}
	{ \textcolor{blue}{#1}}{}}

\newcommand{\ying}[1]{\ifthenelse{\boolean{showcomments}}
    {\textcolor{orange!70!black}{#1}}{}}

\title{Confidence-Mapped Power Flexibility Region of Virtual Power Plant}

\author{Yuxiang Ying, 
        Yifan Su, \IEEEmembership{Member,~IEEE,}
        Bo Hu, \IEEEmembership{Senior Member,~IEEE,}
        and Yanbo Chen, \IEEEmembership{Senior Member,~IEEE}%
\thanks{(Corresponding author: Yifan Su.)}
}

\begin{document}

\maketitle

\begin{abstract}
Stochastic flexibility of a virtual power plant (VPP) is conventionally characterized by power flexibility regions (PFRs) constructed at prescribed confidence levels, which obscures confidence differences among operating points within the PFR and excludes potentially valuable operating points outside the prescribed confidence boundary. This letter proposes a confidence-mapped power flexibility region (CM-PFR), which extends the conventional (P)-(Q) PFR with a confidence dimension by mapping each operating point to its maximum attainable confidence level. To explicitly construct the confidence map, a multiparametric linear programming formulation is developed with active and reactive powers treated as parameters. The resulting piecewise-linear confidence map is then obtained using a feasibility-aware adaptive-sampling procedure. Numerical results show that the proposed approach yields an explicit flexibility region model incorporating confidence levels with high accuracy and efficiency.
\end{abstract}


\section{Introduction}

Power flexibility regions (PFRs) characterize the aggregate active–reactive power capability of virtual power plants (VPPs) at the point of common coupling (PCC) \cite{chen2020aggregate, wang2024stochastic}, allowing system operators to schedule distributed energy resources (DERs) collectively. Given the uncertainties in renewable power generation and load, chance constraints are commonly employed to construct PFRs at \textit{prescribed confidence levels} \cite{wang2024multi,li2026aggregating}.  However, prescribing a single confidence level yields only a coarse characterization of stochastic VPP flexibility. For instance, a 95\% PFR fails to distinguish operating points with 99\% and 95\% confidence, while excluding those with 94.9\% confidence despite their potential flexibility value.

In an early effort to quantify how confidence varies across the (P)–(Q) plane, Ref. \cite{wang2024stochastic} fitted a confidence surface to selected PFR contours. The fit, however, provides no analytical guarantee that the value assigned to each setpoint equals its maximum attainable confidence level. This letter proposes a novel confidence-mapped PFR (CM-PFR), which maps each operating point to its maximum attainable confidence level. The main contributions are twofold:
\begin{enumerate}
\item \textbf{\textit{Modeling.}} We formulate a chance-constrained problem that maximizes the confidence level at each feasible operating point. Unlike conventional PFR models \cite{wang2024stochastic,wang2024multi,li2026aggregating} that treat the confidence level as a fixed parameter, our model treats it as a decision variable, introducing complex nonlinear items into chance constraints. To deal with it, a versatile probability distribution is utilized to model uncertainties, providing analytical quantile function, whose piecewise-linear (PWL) envelopes yield a tractable linear program (LP).



\item \textbf{\textit{Algorithm.}} We utilize the multiparametric linear program (mp-LP) method to construct the CM-PFR by partitioning the VPP (P)–(Q) domain into critical regions (CRs) with affine confidence expressions. The mp-LP method in \cite{guo2022parametric}, adopted to handle model degeneracy, assumes a given feasible domain, yet a VPP’s feasible domain is difficult to determine a priori. To address this issue, we propose a feasibility-aware method that allows the initial domain to contain infeasible setpoints. During CM-PFR construction, we iteratively apply Farkas cuts to exclude infeasible portions, until vertex checks confirm that the remaining region is fully feasible.
\end{enumerate}

\section{CM-PFR Model of VPP}
Consider a VPP with controllable DERs \(\mathcal D\), including dispatchable distributed generators (DGs) and controllable loads, and uncertain DERs \(\mathcal U\), including renewable generators and noncontrollable loads. The resource operating constraints and PCC power balance are written as
\begin{subequations}\label{eq:device_constraints}
    \begin{gather}
        \mathbf{A}_i [P_i,\,Q_i]^{\mathsf{T}}\leq \mathbf{b}_i,
		\quad i\in\mathcal{D}\cup\mathcal{U},
        \\*[3pt]
        P_{\mathrm{PCC}}=\sum_{i\in\mathcal D\cup\mathcal U}P_i,
        \quad
        Q_{\mathrm{PCC}}=\sum_{i\in\mathcal D\cup\mathcal U}Q_i
    \end{gather}
\end{subequations}
where \(P_i\) and \(Q_i\) denote the active and reactive power injections of resource \(i\), with consumption taken as negative. The matrices \(\mathbf A_i\) and vectors \(\mathbf b_i\) specify the resource operating limits, including output bounds and power-factor constraints where applicable. The injections of noncontrollable loads are fixed at their forecast values.

The aggregate active-power quantities of uncertain resources and the regulation margins of controllable resources are defined as
\begin{subequations}\label{eq:rand_variables}
    \begin{gather}
        \bar P_{\mathrm{rand}}^{\max}=\sum_{i\in\mathcal U}\bar P_i^{\max},
        \qquad
        P_{\mathrm{rand}}=\sum_{i\in\mathcal U}P_i,
        \\*[3pt]
        \tilde P_{\mathrm{rand}}^{\max}
        =\bar P_{\mathrm{rand}}^{\max}+\tilde e,
        \\*[3pt]
        H^{\mathrm{up}}=\sum_{i\in\mathcal D}(P_i^{\max}-P_i),
        \quad
        H^{\mathrm{down}}=\sum_{i\in\mathcal D}(P_i-P_i^{\min}),
    \end{gather}
\end{subequations}
where \(\bar P_i^{\max}\) denotes the forecast maximum output of a renewable generator or the negative forecast demand of a noncontrollable load. The aggregate active power of uncertain resources is denoted by \(P_{\mathrm{rand}}\), with \(\bar P_{\mathrm{rand}}^{\max}\) and \(\tilde P_{\mathrm{rand}}^{\max}\) representing its forecast and actual maximum capabilities, respectively. The random variable \(\tilde e\) denotes the aggregate forecast error. For \(i\in\mathcal D\), \(P_i^{\min}\) and \(P_i^{\max}\) are the lower and upper active-power injection limits, respectively; \(H^{\mathrm{up}}\) and \(H^{\mathrm{down}}\) are the upward and downward regulation margins.

The associated chance constraints on aggregate power capability and regulation margins are formulated as
\begin{subequations}\label{eq:rand_constraints}
	\begin{gather}
		\Pr\left\{
		P_{\mathrm{rand}}
		\leq
		\tilde{P}_{\mathrm{rand}}^{\max}
		\right\}
		\geq
		1-\epsilon
		\\[2pt]
		\Pr\left\{
		\bar{P}_{\mathrm{rand}}^{\max}
        -
        \tilde{P}_{\mathrm{rand}}^{\max}
		\leq
		H^{\mathrm{up}}
		\right\}
		\geq
		1-\epsilon
		\\[2pt]
		\Pr\left\{
		\tilde{P}_{\mathrm{rand}}^{\max}
		-
		\bar{P}_{\mathrm{rand}}^{\max}
		\leq
		H^{\mathrm{down}}
		\right\}
		\geq
		1-\epsilon
	\end{gather}
\end{subequations}

Let \(\boldsymbol\theta:=[P_{\mathrm{PCC}},Q_{\mathrm{PCC}}]^{\mathsf T}\) denote the PCC operating point. The PFR at a prescribed confidence level \(1-\epsilon\) is defined as
\begin{equation}
	\mathcal{F}(\epsilon)
	=
	\left\{
	\boldsymbol\theta
	\mid
	\exists \,\boldsymbol x, (1)-(3)
	\right\}
    \label{PFR}
\end{equation}
where \(\boldsymbol x\) collects the internal decision variables of the VPP.


The fixed-confidence PFR obscures confidence differences among operating points within it and excludes points that may remain feasible at lower confidence levels. To address these limitations, we define the corresponding CM-PFR:
\begin{gather}
\mathcal{F}_{\mathrm{CM}}
=
\left\{
(\boldsymbol{\theta},\rho)
\;\middle|\;
\rho=\rho^*(\boldsymbol{\theta})
\right\}
\label{CM-PFR} \\
\rho^*(\boldsymbol{\theta}) = \max_{\boldsymbol{x},\epsilon\in[\underline\epsilon,\overline\epsilon]} ~ 1-\epsilon, ~~\text{s.t.} ~ (1)-(3) \label{CM-rho}
\end{gather}
where \([\underline\epsilon,\overline\epsilon]\) is a given range. The mapping is defined only for operating points where~\eqref{CM-rho} is feasible.

\begin{remark}
The proposed CM-PFR generalizes conventional fixed-confidence PFRs, as the PFR at any prescribed violation probability $\epsilon_0\in[\underline{\epsilon},\overline{\epsilon}]$ can be recovered by
\begin{equation}
\mathcal{F}(\epsilon_0)
=
\left\{
\boldsymbol{\theta}
\;\middle|\;
\exists\,\rho \geq 1-\epsilon_0,\;
(\boldsymbol{\theta},\rho)
\in \mathcal{F}_{\mathrm{CM}}
\right\}.
\end{equation}
\end{remark}


\section{CM-PFR Construction Algorithm}
\subsection{Parametric Confidence Formulation}


To construct the CM-PFR, we reformulate the confidence maximization problem in \eqref{CM-rho}, treating the PCC injections \(\boldsymbol\theta\) as parameters. At a fixed confidence level, chance constraints can be reformulated into deterministic equivalents using fixed quantiles. In \eqref{CM-rho}, however, \(\epsilon\) is a decision variable, so the associated quantiles must be explicitly represented as functions of \(\epsilon\). Accordingly, a fitted versatile distribution is utilized to model the aggregate forecast error \(\tilde e\), whose analytical inverse cumulative distribution function (CDF) is given by \cite{zhang2013versatile}
\begin{equation}
	F_{\tilde{e}}^{-1}(\tau)
	=
	\gamma_{e}
	-
	\frac{1}{\alpha_{e}}
	\ln\left(
	\tau^{-1/\beta_{e}}-1
	\right),
	\qquad
	0<\tau<1 
	\label{eq:inverse_cdf}
\end{equation}
where $\alpha_e$, $\beta_e$, and $\gamma_e$ are the parameters of the fitted versatile distribution, and $\tau$ denotes a cumulative probability. Under this fitted distribution, the chance constraints in \eqref{eq:rand_constraints} are equivalently reformulated as
\begin{equation}
	\begin{aligned}
		P_{\mathrm{rand}}
		-
		\overline{P}_{\mathrm{rand}}^{\max}
		&\leq
		F_{\tilde{e}}^{-1}(\epsilon),
		\\
		-
		H^{\mathrm{up}}
		&\leq
		F_{\tilde{e}}^{-1}(\epsilon),
		\\
		F_{\tilde{e}}^{-1}(1-\epsilon)
		&\leq
		H^{\mathrm{down}}.
	\end{aligned}
	\label{eq:deterministic_constraints}
\end{equation}

The inverse-CDF terms in \eqref{eq:deterministic_constraints} remain nonlinear in \(\epsilon\). To obtain an LP-compatible formulation, they are approximated by envelopes over \([\underline{\epsilon},\overline{\epsilon}]\).  Let \(\boldsymbol{y}:=[\boldsymbol{x}^{\mathsf T},\epsilon]^{\mathsf T}\). With these approximations and the equivalent objective of minimizing \(\epsilon\), the confidence maximization problem in \eqref{CM-rho} takes the form of the following mp-LP:
\begin{equation}
\begin{aligned}
v(\boldsymbol{\theta})
=
\min_{\mathbf{y}}
\quad
\boldsymbol{f}^{\mathsf{T}}\mathbf{y},~~
\text{s.t.}~\mathbf{A}\mathbf{y}
\leq
\mathbf{b}
+
\mathbf{B}\boldsymbol{\theta}
\end{aligned}
\label{model:standard_mplp}
\end{equation}
where \(\mathbf A\), \(\mathbf B\), \(\boldsymbol b\), and \(\boldsymbol f\) are constant coefficients, with \(\boldsymbol{\theta}\) serving as the parameter vector. 

Here, \(\boldsymbol f^{\mathsf T}\boldsymbol y=\epsilon\), so \(v(\boldsymbol{\theta})\) gives the optimal violation probability under the PWL approximation. Let \(\hat{\rho}^{*}(\boldsymbol{\theta})\) denote the corresponding optimal confidence. Then, 
\begin{equation}
	\hat{\rho}^{*}(\boldsymbol{\theta})
	=
	1-v(\boldsymbol{\theta})
\end{equation}
Constructing the confidence mapping under the PWL approximation therefore reduces to determining the optimal value function (OVF) \(v(\boldsymbol{\theta})\).

\subsection{Feasibility-Aware CM-PFR Construction}
For any feasible \(\boldsymbol{\theta}\), strong duality gives the following dual representation:
\begin{equation}
v(\boldsymbol{\theta})
=\max_{\mathclap{\boldsymbol{\lambda}\in\Lambda}}
\boldsymbol{\lambda}^{\mathsf{T}}
(\mathbf{b}+\mathbf{B}\boldsymbol{\theta}),
\,\Lambda=
\{\boldsymbol{\lambda}\mid
\mathbf{A}^{\mathsf{T}}\boldsymbol{\lambda}=\mathbf{f},
\,\boldsymbol{\lambda}\leq\mathbf{0}\}
\label{dual_LP}
\end{equation}
where the dual feasible set \(\Lambda\) is independent of \(\boldsymbol{\theta}\). 
The OVF can therefore be expressed as the pointwise maximum of the affine functions associated with the extreme points of \(\Lambda\):
\begin{equation}
	v(\boldsymbol{\theta})
	=
	\max_{\boldsymbol{\lambda}_i \in \operatorname{vert}(\Lambda)}
	\boldsymbol{\lambda}_i^{\mathsf{T}}
	\left(
	\mathbf{b}
	+
	\mathbf{B}\boldsymbol{\theta}
	\right)
\end{equation}
Accordingly, \(v(\boldsymbol{\theta})\) is convex PWL, while \(\hat{\rho}^*(\boldsymbol{\theta})=1-v(\boldsymbol{\theta})\) is concave PWL over the feasible parameter domain. The parameter region where an affine piece is active is a CR.

Constructing the CM-PFR requires identifying the feasible parameter domain and its confidence mapping. We build on the OVF-based adaptive sampling method in \cite{guo2022parametric}, which uses regional error evaluation to identify new dual affine pieces and refine the OVF approximation and CR partition. However, this method assumes feasibility throughout the parameter domain, whereas the candidate PFR domain may contain infeasible operating points. We therefore incorporate Farkas cuts to exclude infeasible parameters and vertex feasibility checks to verify feasibility throughout each CR.

To handle potentially infeasible parameters, we maintain a working domain \(\Theta\), initialized to the prescribed bounded polyhedral domain \(\Theta_0\). At each point \(\boldsymbol{\theta}^{k}\in\Theta\) obtained from initial sampling or regional error searches, we check the feasibility of the primal LP~\eqref{model:standard_mplp} with \(\boldsymbol{\theta}=\boldsymbol{\theta}^{k}\). If feasible, an optimal dual solution yields an affine piece for the OVF approximation. Otherwise, Farkas' lemma provides a certificate \(\boldsymbol{\mu}^{k}\) satisfying
\begin{equation}
     \boldsymbol{\mu}^{k}\geq0,\qquad \mathbf A^{\mathsf T}\boldsymbol{\mu}^{k}=0,\qquad (\boldsymbol{\mu}^{k})^{\mathsf T} (\boldsymbol b+\mathbf B\boldsymbol{\theta}^{k})<0
\end{equation}

All feasible parameters satisfy
\begin{equation}
    (\boldsymbol{\mu}^{k})^{\mathsf T} (\boldsymbol b+\mathbf B\boldsymbol{\theta})\geq0
    \label{cut}
\end{equation}
which defines a valid cut for refining \(\Theta\) while excluding \(\boldsymbol{\theta}^{k}\) and preserving all feasible parameters. 

The dual solutions obtained at feasible samples and candidates are collected in \(\Lambda_c\subseteq\Lambda\). The pointwise maximum of their affine pieces gives the current OVF approximation:
\begin{equation}
\tilde{v}(\boldsymbol{\theta})
=
\max_{\boldsymbol{\lambda}_i \in \Lambda_c}
\boldsymbol{\lambda}_i^{\mathsf{T}}
\left(\mathbf{b}+\mathbf{B}\boldsymbol{\theta}\right)
\end{equation}
The associated CRs partition the current \(\Theta\) according to the dominant affine pieces. Regional error searches over these CRs generate further candidates to refine the OVF approximation or \(\Theta\). Whenever new affine pieces or cuts are added, the OVF 
approximation and CR partition are updated.

Since candidate evaluation alone cannot guarantee feasibility throughout a CR, vertex feasibility checks are performed when neither new cuts nor improvements in the OVF approximation are obtained. Any infeasible vertex generates an additional Farkas cut via \eqref{cut}, while feasibility of all vertices guarantees feasibility throughout the CR.

A CR is accepted only if it is feasible and its maximum approximation error is within the tolerance $\eta$. The procedure terminates when all CRs are accepted, yielding the exact feasible parameter domain within $\Theta_0$ and a confidence mapping $1-\tilde v(\boldsymbol{\theta})$ with approximation error bounded by $\eta$. Algorithm 1 summarizes the procedure.




\begin{algorithm}[t]
    \caption{Feasibility-Aware CM-PFR Construction}
    \label{alg:ovf_construction}
    \begin{algorithmic}[1]

        \STATE Initialize \(\Theta\gets\Theta_0\),
        tolerance \(\eta\), and initial samples

        \STATE \parbox[t]{0.86\linewidth}{
            Check each initial sample \(\boldsymbol{\theta}^{k}\):\\
            \hspace*{\algorithmicindent}
            feasible: add its dual affine piece;\\
            \hspace*{\algorithmicindent}
            infeasible: refine \(\Theta\) via \eqref{cut}
        }

        \STATE Construct the OVF approximation and CRs

        \REPEAT

            \STATE Search CRs via \cite{guo2022parametric};
            process candidates with search value \(>\eta\) as in line~2

            \STATE For CRs without effective updates,
            check all vertices and cut infeasible ones via \eqref{cut}

            \STATE Accept CRs with verified feasibility
            and error \(\leq\eta\)

            \STATE Update the OVF approximation and CRs

        \UNTIL{no update occurs and all current CRs are accepted}

        \STATE \textbf{Output:}
        \(\Theta\), CRs, and \(\tilde v(\boldsymbol{\theta})\)

    \end{algorithmic}
\end{algorithm}

\section{Case Studies}
\begin{figure}[t]
	\centering
	\includegraphics[width=0.7\linewidth]{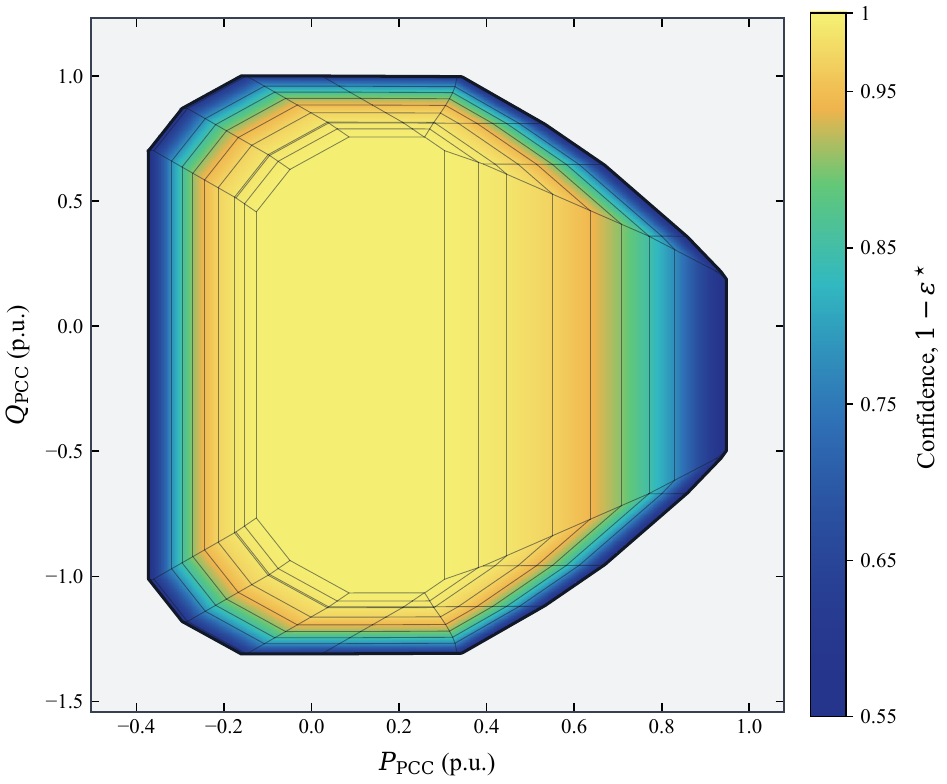}
	\caption{The CM-PFR with the associated CR partition.}
	\label{fig:confidence_map}
\end{figure}

Numerical studies are conducted on a VPP comprising five DGs, four renewable generators, one controllable load, and two noncontrollable loads. The confidence range is set to \([0.550,0.995]\). Applying Algorithm 1 to the mp-LP in \eqref{model:standard_mplp} yields the CM-PFR, visualized in Fig.~\ref{fig:confidence_map} as a confidence heatmap over the refined PCC domain.
The resulting domain is partitioned into 155 CRs, each with an affine confidence map.
To validate the explicit confidence map, the corresponding LP is solved independently at each point of a \(200\times200\) grid. The explicit map matches the LP-based feasibility classification, with a maximum error of $1.12\times10^{-13}$ in $\hat{\rho}^*$.

Table~\ref{tab:quantitative_comparison} compares the proposed method with PFR-based reconstruction \cite{wang2024stochastic} in accuracy and construction time. Accuracy is assessed by RMSE against a Monte Carlo reference on a $200\times200$ PCC grid using 1,200 samples from the fitted versatile distribution. At each point, the reference is the minimum empirical satisfaction probability of \eqref{eq:rand_constraints} under the dispatch recovered from the proposed LP. The proposed 
method achieves a 33.79\% lower RMSE (0.0096 vs. 0.0145) and a 26.80\% shorter construction time (14.83 s vs. 20.26 s).


\begin{table}[t]
\caption{\MakeUppercase{Accuracy and Computational Efficiency}}
\label{tab:quantitative_comparison}
\centering

\setlength{\tabcolsep}{6pt}
\setlength{\aboverulesep}{0.2ex}
\setlength{\belowrulesep}{0.2ex}

\begin{tabular}{lccc}
\toprule
\textbf{Metric}
& \textbf{Proposed}
& \textbf{Ref. \cite{wang2024stochastic}}
& \textbf{Improvement} \\
\midrule
RMSE
& 0.0096
& 0.0145
& 33.79\% \\
Construction time (s)
& 14.83
& 20.26
& 26.80\% \\
\bottomrule
\end{tabular}
\end{table}

\section{Conclusion}
This letter proposes a CM-PFR that explicitly maps each PCC operating point to its maximum attainable confidence level. By treating the confidence level as a decision variable and employing a PWL approximation of the uncertainty distribution, the chance-constrained problem is reformulated as an mp-LP. A feasibility-aware adaptive algorithm is then developed to construct the explicit PWL confidence map, allowing infeasible setpoints in the initial (P)–(Q) domain and progressively eliminating them through Farkas cuts.
Numerical results demonstrate high accuracy and efficiency of the proposed CM-PFR method.
\bibliographystyle{IEEEtran}
\bibliography{references}

\end{document}